\documentclass[trackchanges, twocolumn]{aastex701}
\usepackage{verbatim}
\usepackage{subcaption}
\usepackage{todo_notes}
\usepackage{savesym}
\savesymbol{tablenum}
\usepackage{siunitx}
\usepackage{upgreek}
\restoresymbol{SIX}{tablenum}
\newcommand{\degree}{\ensuremath{^{\circ}}}
\newcommand{\agphi}{\ensuremath{A_{\rm g}\Phi}}
\newcommand{\medagphi}{\ensuremath{\widetilde{A_{\rm g}\Phi}}}

\usepackage{amsmath}

\begin{document}

\title{Inferring the Size of Directly-Imaged Exoplanets Using Solar System Phase Curves}

\author[0000-0003-4471-1042]{Gabrielle Suissa}
\affiliation{Department of Astronomy and Astrobiology Program, University of Washington, Box 351580, Seattle, Washington 98195, USA}
\email[show]{suissa@uw.edu}

\author[0000-0002-3196-414X]{Tyler D. Robinson}
\affiliation{Lunar \& Planetary Laboratory, University of Arizona, Tucson, AZ 85721 USA}
\affiliation{Habitability, Atmospheres, and Biosignatures Laboratory, University of Arizona, Tucson, AZ 85721, USA}
\affiliation{NASA Nexus for Exoplanet System Science Virtual Planetary Laboratory, University of Washington, Box 351580, Seattle, WA 98195,  USA}
\email{tdrobin@arizona.edu}

\author[0000-0002-0802-9145]{Eric Agol}
\affiliation{Department of Astronomy and Astrobiology Program, University of Washington, Box 351580, Seattle, Washington 98195, USA}
\email{agol@uw.edu}

\author[0000-0002-5251-2943]{Mark S. Marley}
\affiliation{Lunar \& Planetary Laboratory, University of Arizona, Tucson, AZ 85721 USA}
\email{marley@lpl.arizona.edu}

\author[0000-0002-4321-4581]{L. C. Mayorga}
\affiliation{Johns Hopkins Applied Physics Laboratory, Laurel, MD 20723, USA}
\email{laura.mayorga@jhuapl.edu}

\author[0009-0000-4203-7141]{Daniel D. Wenkert}
\affiliation{Jet Propulsion Laboratory, California Institute of Technology, 4800 Oak Grove Drive, Pasadena, CA 91109, USA}
\email{daniel.wenkert@jpl.nasa.gov}

\begin{abstract}

Inferring an exoplanet's size from direct imaging observations in reflected light can be challenging due to a degeneracy between planetary radius and reflectivity\,---\,small, reflective worlds can appear equally as bright as large, absorptive worlds. However, a retrieved radius need not be fully degenerate with reflectivity due to the physical bounds on, and prior measurements of, planetary reflectance. We explore using a curated dataset of the phase-dependent reflectance of all solar system planets as well as Titan to create a true statistical prior that can be applied when inferring a planetary size from phase-dependent brightness measurements. As a simple test case, we use a median solar system phase curve to show how well the radius of solar system bodies could be inferred from a brightness measurement at a known planet-star separation. As a more robust experiment, we fit the phase-dependent solar system data with a log-normal distribution to generate a statistical prior and, then, use this prior to explore radius inferences for modeled Jupiter- and Neptune-like exoplanets in scenarios where the brightness and orbit measurements are realistically uncertain. We find that the inferred radii are typically $10\%-40\%$ within the true value. Furthermore, these experiments show that confidence intervals on the inferred radius are dominated by the solar system prior even when the flux ratio and orbital distance measurements have large (20\%) uncertainty. Our solar system phase curve prior could be adopted into reflected light retrieval tools and provides a complementary solution to the challenging ``radius-albedo degeneracy.''

\end{abstract}

\section{Introduction}

The National Academies' 2020 Decadal Survey on Astronomy and Astrophysics \citep[Astro2020; ][]{decadal2020} outlined a technology and science development plan that would lead to the reflected-light detection and characterization of roughly 25 potentially Earth-like planets orbiting in the habitable zones of nearby Sun-like stars. The Habitable Worlds Observatory \citep[HWO;][]{feinbergetal2024}, a next Great Observatory currently being developed by NASA, would deliver the required capabilities to meet the exo-Earth survey and characterization challenges set forth in Astro2020. Work is already under way to understand how a 6\,m-scale, coronagraph-equipped, space-based telescope could both execute a survey for small habitable zone worlds \citep{morganetal2022,starketal2024} and follow up with spectroscopy for characterizing key targets \citep{fengetal2018,damiano&hu2021,gomezbarrientosetal2023,halletal2023,latoufetal2023,salvadoretal2024,youngetal2024,damianoetal2025,ulsesetal2025}.

A challenge for exoplanet characterization in reflected light is the so-called ``radius-albedo degeneracy.'' Put succinctly, small, reflective worlds can appear equally as bright to large, absorptive worlds. While this degeneracy has been shown to not hold for Earth-like worlds \citep{fengetal2018,robinson&salvador2022,salvadoretal2024,damianoetal2025} where the detection of a Rayleigh scattering feature enables the separation of the prior-known phase-dependent reflectance in the Rayleigh limit from the planetary size, the degeneracy may still prove problematic for a wide variety of other world types \citep{nayaketal2017}. Given that knowledge of a world's radius is central to categorizing the planet \citep{Alei:2026} and understanding its bulk density \citep{valenciaetal2025} and climate \citep{kastingetal1993,kopparapuetal2014}, novel avenues should be explored for constraining planetary size from reflected-light observations.

In our solar system, ground-based telescopes and interplanetary spacecraft have provided a wealth of information on the phase- and wavelength-dependent brightness of a diversity of planets and moons \citep{Mallama:2002, Mallama:2006, Mallama:2017, Thorpe:1977, Mayorga:2016, GarciaMunoz:2017, Mayorga:2020, Pollack:1986}. Observations of solar system phase curves are especially abundant at visual wavelengths, which aligns with the broad bandpass that an HWO-like mission would use to conduct a survey for exo-Earths \citep{gaudietal2018,robergeetal2018}. Since the observed brightness of an exoplanet in reflected light convolves together its phase curve and its size, solar system-derived prior measurements of planetary phase curves can then help to constrain exoplanet sizes by breaking the degeneracy between radius and albedo.

The work that follows aims to explore how measured phase curves for solar system worlds can function as a prior when attempting to infer the size of a directly-imaged exoplanet. In Section~\ref{sec:methods}, we present a collection of visual phase curves of key solar system planets and moons collected from the existing literature. Section~\ref{sec:results} both tests and explores a range of approaches for using a collection of solar system phase curves for inferring the size of a directly-imaged exoplanet, including cases where the exoplanet orbital distance and phase angle are uncertain. Section~\ref{sec:discussion} examines the positive and negative aspects of using solar system phase curves as a ``prior'' when characterizing directly-imaged exoplanets. Finally, our main take-home points are given in Section~\ref{sec:conclusions}.

\section{Methods}
\label{sec:methods}
Directly imaging an exoplanet requires resolving the light from the host star that reflects off the planet. The contrast between the flux of the planet's reflected light and the flux of the host star, otherwise known as the planet-to-star flux ratio, is defined as,  
\begin{equation}
    \label{eq:fluxratio}
    \frac{F_{\rm p}}{F_{\rm s}} = A_{\rm g} \Phi(\alpha)\left( \frac{R_{\rm p}}{d} \right)^{\!2} \ ,
\end{equation}
where $R_{\rm p}$ is the radius of the planet, $d$ is the distance between the planet and the star at the time of observation, $A_{\rm g}$ is the geometric albedo, and $\Phi(\alpha)$ is the planetary phase function dependent on the phase angle $\alpha$ (i.e., the star-planet-observer angle). Both the geometric albedo and the planetary phase function are wavelength-dependent, but we omit this in our notation. Note that the geometric albedo quantifies the full-phase reflectivity of the planet and is formally defined as the ratio between the planetary reflected flux observed at full phase to that of a flat Lambertian disk with a flux albedo of one. For more details of different measurements of planet reflectivity, see the Appendix of \citet{Robinson:2025}. 


The phase function, $\Phi(\alpha)$, describes how the planet's brightness changes across different phases. The phase function is  normalized; it equals 1 when the planet is at full phase (superior conjunction; $\alpha = 0\degree$), and 0 when the planet is at new phase (inferior conjunction; $\alpha = 180\degree$). Multiplied together, the geometric albedo and the phase function ($A_{\rm g}\Phi(\alpha)$) yield a phase curve that represents the phase-dependent reflectivity of the planet\,---\,a term that we denote as ``\agphi''. 

Equation~\ref{eq:fluxratio} indicates that for a given observed planet-to-star flux ratio, there exist degeneracies between the planetary radius, the geometric albedo, the phase function, the phase angle, and the orbital distance. While the phase angle and orbital distance can be known a priori from repeat astrometric observations for direct imaging observations \citep[e.g.,][]{Guimond&Cowan:2019, Bruna:2023, Hasler:2026}, there remains a degeneracy between the radius and \agphi. It can therefore be difficult to distinguish between a small planet with a high reflectivity and a larger, less reflective planet. To break this degeneracy, we turn to measurements of \agphi~for solar system worlds. We collect phase curves from previous works that include data from ground-based observations as well as planetary missions such as Cassini, Viking, and Voyager. These phase curves are presented as $A_{\rm g} \Phi(\alpha)$, where $A_{\rm g}$ determines the y-intercept of the phase curve and  $\Phi(\alpha)$ dictates its shape. We select our data to be as close to V-band as possible, because HWO's exoplanet survey will be conducted at visual wavelengths \citep{LUVOIR:2019, Gaudi:2020, Stark:2024}.  

\subsection{Data Collection}
\label{subsec:data}
In the following sections we describe the sources of our data as well as any adjustments or conversions we make to obtain \agphi~for each solar system body. 

\subsubsection{Mercury}

\citet{Mallama:2002} obtained whole disk photometric observations of Mercury using the Large Angle and Spectrometric Coronagraph (LASCO) instrument on the SOHO (Solar and Heliospheric Observatory) spacecraft. These measurements, taken near superior injunction ($2\degree < \alpha < 22\degree$) and inferior injunction ($160\degree < \alpha < 170\degree$), were transformed to $V$ magnitudes and combined with ground-based observations to obtain a wide-range photometric phase curve. The authors fit the data with a polynomial and provide the coefficients \citep[][; their Table~V]{Mallama:2002}. They note that the polynomial is a good fit with the exception of large phase angles ($\alpha > 165\degree$). We convert the polynomial function from units of $V$ magnitudes to units of $A_{\rm g}\Phi$ with, 
\begin{equation}
    A_{\rm g} \Phi = \left(\frac{a}{R}\right)^2 \cdot 10^{0.4(m_\odot - m_{\rm V})} \ ,
\end{equation}
where $m_{\rm V}$ is the $V$ magnitude observation, $m_\odot$ is the apparent magnitude of the Sun, $a$ is the semi-major axis of Mercury, and $R$ is the radius of Mercury.  The resulting phase curve demonstrates an ``opposition effect,'' or a surge of brightness when the planet approaches opposition ($\alpha = 0\degree$). This luminosity surge is disproportionately greater than the increase in the fraction of the disk that is illuminated and is due to the reflectance properties of regolith, which causes coherent backscattering and shadow hiding \citep{Hapke:1998, Shkuratov:1999}.

\subsubsection{Venus}
\cite{Mallama:2006} employ similar techniques to obtain the V band phase curve of Venus. They combine ground-based observations ($2\degree < \alpha < 163\degree$) with SOHO/LASCO photometry for extreme phase angles ($6.1\degree < \alpha < 10.9\degree$ and $169.2\degree < \alpha < 179.0\degree$). \citet{Garcia-Munoz:2014} adopted this phase curve, normalized it into units of $A_g\Phi$, and fit the observations using a multiple-scattering radiative transport model that describes the Venusian atmosphere. We use the \citet{Garcia-Munoz:2014} model fit in our work. The Venus phase curve encodes the properties of the planet's clouds. The phase function shows a local maximum at $\alpha \sim 11\degree$ followed by a local minimum at $\alpha \sim 6\degree$. \citet{Garcia-Munoz:2014} identify this feature as a glory, an optical phenomenon caused by backscattering from spherical droplets. The glory indicates that the clouds on Venus are liquid, as only liquid clouds are composed of spherical droplets. Venus' large geometric albedo\,---\,one of the largest in the Solar System\,---\,is attributed to its thick cloud cover.

\subsubsection{Earth}
We incorporate the phase function and geometric albedo of the Earth from \citet{Robinson:2025}. Because we live on the Earth, it has been historically difficult to obtain robust measurements of our planet's phase-dependent brightness. One technique to infer the Earth's brightness is by observing Earthshine, or the light from the Earth reflected by the non-illuminated portion of the near side of the Moon. \citet{Robinson:2025} processed over 500 phase-dependent Earthshine measurements from previous works, and combined these data with other measurements by the space-based missions DSCOVR, EPOXI, Galileo, and LCROSS. The observations are taken across the visual spectrum (400--700\,nm) and at phases ranging from 2$\degree$ to 145$\degree$. \citet{Robinson:2025} fit the data with a Henyey-Greenstein function, which we reproduce in this work. Earth's phase curve is non-Lambertian, with no evidence of a surge of brightness near opposition. The geometric albedo is smaller than most other solar system planets due to the generally low reflectance of oceans when viewed in backscatter.

\subsubsection{Mars}
The Viking Orbiter took photometric observations of Mars from July to November 1976 at phase angles ranging from 0\degree~to 135\degree~\citep{Thorpe:1977}. We adopt the clear filter (532\,nm) disk-integrated phase function, normalized to one. To obtain a phase curve, we then multiply this phase function with a geometric albedo of 0.170, calculated by \citet{Mallama:2017} using ground-based photometry in V band. In comparison to the phase curve provided by previous post-dust-storm Mariner 9 reconnaissance observations in 1972 \citep{Thorpe:1973}, \citet{Thorpe:1977} noted limb darkening and an increase of the backscattering peak at lower phase angles in the Viking Orbiter data. This potentially points to seasonal changes in the Martian atmosphere or surface. \\

\subsubsection{Jupiter}
The Cassini Imaging Science Subsystem (Cassini/ISS) took images of Jupiter during its Millenium flyby from October 2000 to March 2001. These observations, ranging from phase angles of 0\degree~to 140\degree~were processed by \citet{Mayorga:2016} into normalized phase functions for different Cassini filters. We choose the CL1GRN filter (effective wavelength of 568\,nm) and use the provided coefficients of a fifth-order polynomial fit to the data \citep{Mayorga:2016}. We multiply this analytical phase curve by a geometric albedo of 0.652 (at 565\,nm) from analysis of Cassini/ISS data from \citet{Li:2018}. We then validate this $A_g\Phi$ phase function against Cassini/ISS phase-dependent $A_g\Phi$ data from \citet{Heng&Li:2021}; they are consistent with each other. At small phase angles, Jupiter's phase curve displays a steep slope resulting in a peak, or a cusp, similar to that of Mercury and Mars. Jupiter's cusp effect remains unexplained, but it is perhaps due to coherent backscattering due to large cloud particles \citep{Dyudina:2016, Heng&Li:2021}. 

\subsubsection{Saturn}
In 1979, Pioneer 11 imaged two different latitudes of Saturn -- a bright zone and a dark belt -- in both red and blue wavelengths at twelve different phase angles between 13\degree and 151\degree~\citep{Tomasko:1980}. These observations allowed \citet{Dones:1993} to derive scattering properties for the planet, which were then used by \citet{Dyudina:2005} to calculate the full disk-averaged luminosity of simulated Saturns at various viewing geometries. For this work, we choose a ringless, simulated Saturn with 10\% oblateness as viewed from the equator from \citet{Dyudina:2005}. The phase curve for this simulated Saturn is for red visible light only (0.6--0.7\,$\upmu$m) because their model was better validated at red wavelengths. If blue wavelengths were incorporated, we would expect the \agphi~phase curve to be dimmer due to the absorption of photochemical hazes, but we don't expect this difference to influence our results. 

\subsubsection{Titan}
\citet{GarciaMunoz:2017} produced Titan's phase curve from Cassini/ISS images at phase angles $\alpha < 165\degree$ taken between the years 2004 and 2015. We use the model fit to the phase curve data in the CL1GRN filter. Titan's phase curve is particularly unique; \citet{GarciaMunoz:2017} find that, at many wavelengths, Titan is brighter at twilight ($\alpha > 150\degree$) than at full phase. This is due to efficient forward scattering by the haze particles in the moon's upper atmosphere. In wavelengths where hazes or methane are efficiently absorbed, Titan's dayside is darkened further, enhancing this effect \citep{Cooper:2025}. We clip the model fit and limit it to $\alpha < 165\degree$ as the extreme large phases are unconstrained. 

\subsubsection{Uranus}

\begin{figure*}[ht]
    \centering
    \includegraphics[width=0.8\linewidth]{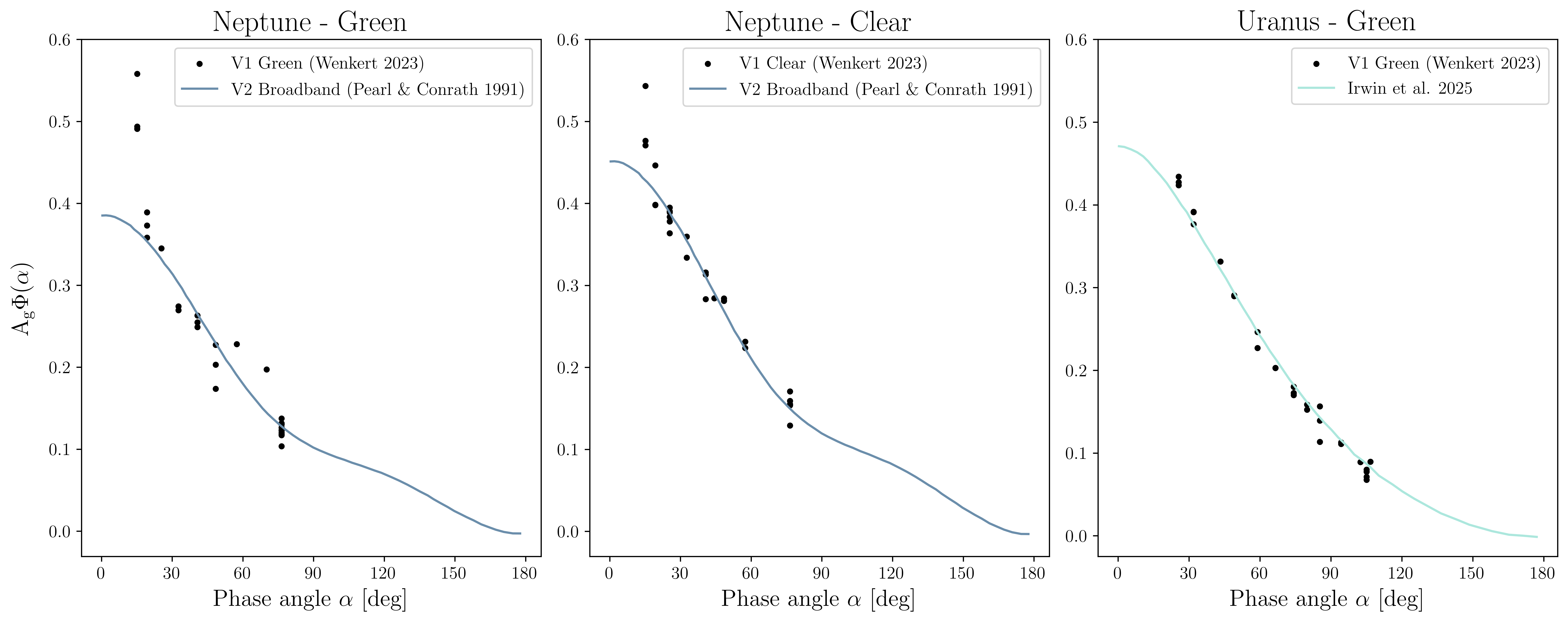}
    \caption{Left panel: Voyager 2 broadband phase curve of Neptune from \citet{Pearl:1991} scaled to Voyager 1 measurements in the Green filter from \citet{Wenkert:2023}. We use this phase curve for our study. Center panel: Voyager 2 broadband phase curve from \citet{Pearl:1991} scaled to Voyager 1 measurements in the Clear filter from \citet{Wenkert:2023}. Right panel: Phase curve of Uranus from \citet{Irwin:2025} against Voyager 1 measurements of Uranus in the Green filter from \citet{Wenkert:2023}. }
    \label{fig:neptune}
\end{figure*}

\citet{Irwin:2025} used measurements of Uranus from HST/STIS, Gemini/NIFS, and IRTF/SpeX from 2000 to 2009 as the basis for their atmospheric aerosol model. They then used a seasonal variation model to produce modeled phase curves for the gas giant. When adjusted for the correct time of year, their model matches reasonably well with Voyager 2 Infrared Interferometer Spectrometer (Voyager 2/IRIS) data taken in January 1986 \citep{Pearl:1990}; the authors suggest that the slight differences are due to small photometric uncertainties. For this work, we adopt the modeled phase curve convolved with the Voyager 1 Imaging Science Subsystem (Voyager 1/ISS) Green filter. Uranus's phase curve does not display an opposition surge due to backscattering; Voyager 1 observations from phase angles of 0$\degree$ to 85$\degree$ disfavor models that incorporate a strong backscattering peak caused by haze particles \citep{Pollack:1986}. 

\subsubsection{Neptune}
Phase curves for the ice giants, especially Neptune, are difficult to obtain from the literature. \citet{Wenkert:2023}, however, have reprocessed Voyager 1 cruise images of both Uranus and Neptune. Voyager 1's Imaging Science Subsystem Narrow Angle camera (ISS-NA) took images of Neptune between 1980 and 1990 from up to $\sim$8 AU afar during interplanetary cruise. Although most images were lost or corrupted, \citet{Wenkert:2023} reprocessed 104 images of Neptune across six different filters ranging from phase angles between 15$\degree$ and 82$\degree$. The calibration error for Voyager 1/ISS photometric observations is 10$\%$ \citep{Karkoschka:2015, Danielson:1981}. We use the reprocessed data for the Green filter to obtain a partial phase curve (black points shown in Figure~\ref{fig:neptune}, left panel). We then combine this with observations from  Voyager 2's Neptune flyby using the Infrared Interferometer Spectrometer (IRIS) \citep{Pearl:1991}. These measurements were taken in August 1989 using the broadband channel (0.3--1.9\,$\upmu$m) from phase angles between 13$\degree$ to 49$\degree$, as well as 133$\degree$--134$\degree$. \citet{Pearl:1991} used full-disk images and calculated estimated full-disk signals from latitudinal scans of the planet to create a sparse broadband phase curve in units of IRIS data numbers, to which they fit a third-order polynomial (see their Figure 4). 

For this work, we scale the \citet{Pearl:1991} polynomial to roughly match the partial phase curve data points from \citet{Wenkert:2023} (see Figure~\ref{fig:neptune}, left panel). The polynomial is not a perfect fit to the Voyager 1 observations, especially at lower phase angles where the Voyager 1 data have higher uncertainties than mid-phase observations due to incorrect choices of exposure durations (Wenkert, D.D., 2026, personal communication). However, we believe that this estimated Neptune phase curve serves our purpose for exoplanetary extrapolation. For completeness, we also provide the Voyager 1 data in the Clear filter against the scaled version of the \citet{Pearl:1991} polynomial based on the Voyager 2 Broadband data, which agree well except for lower phase angles (Figure~\ref{fig:neptune}, center panel). For further validation, Figure~\ref{fig:neptune} also shows the reprocessed Uranus data from \citet{Wenkert:2023} in comparison to the analysis from \citet{Irwin:2025}; they match well, and we continue to use the \citet{Irwin:2025} analytic phase curve for Uranus in this work (see section above) due to its wider phase angle coverage.

\section{Results}
\label{sec:results}


We first describe the properties of the solar system phase curves we have collected (\S \ref{sec:ssphase}), followed by a derivation of the median phase curve (\S \ref{sec:sstest}). We then evaluate the accuracy and precision of assuming this median curve when deriving the properties of an exoplanet with an unknown phase curve (\S \ref{sec:precision}).  Finally, we report the results of estimating the radii of simulated directly-imaged exoplanets using the solar system phase curve as a prior (\S \ref{sec:montecarlo}).

\subsection{Solar System Phase Curves} \label{sec:ssphase}

\begin{figure*}[ht]
    \centering
    \includegraphics[width=0.8\linewidth]{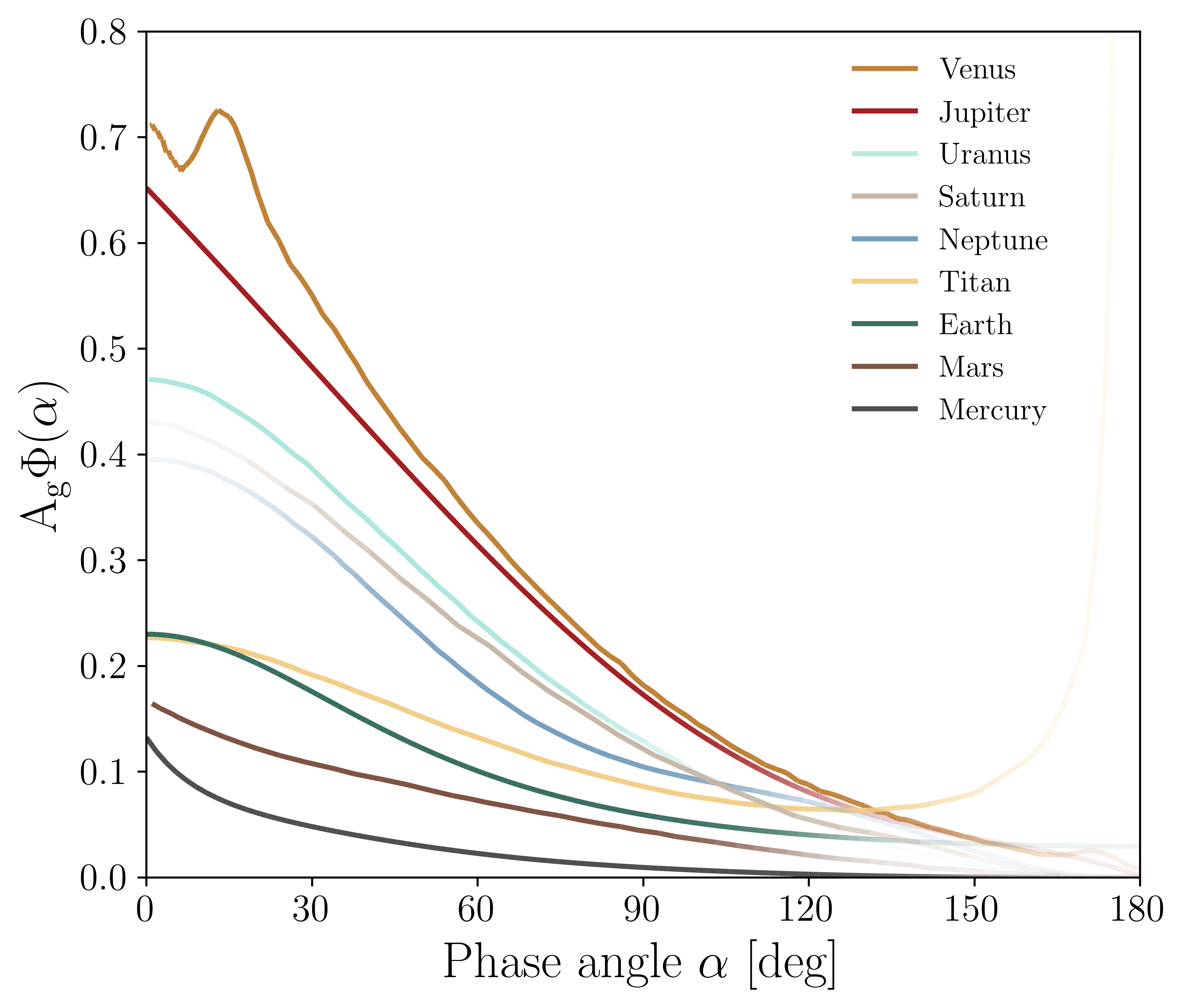}
    \caption{Collection of \agphi~phase curves close to V-band for different solar system bodies. Faded regions represent regions of phase angles where data is extrapolated.}
    \label{fig:solarsystem_agphi}
\end{figure*}

Figure~\ref{fig:solarsystem_agphi} provides our collection of \agphi~phase curves close to V-band for different solar system bodies. The faded out colors represent phase regions where the data is extrapolated and not based on observations. At full phase (0$\degree$), the reflectivity of the planets/moons can generally be divided into two groups. Venus, Jupiter, Saturn, Uranus, and Neptune are the more reflective worlds, with geometric albedos approximately greater than 0.4. The dimmer worlds\,---\,Titan, Earth, Mars, and Mercury\,---\,all have geometric albedos less than 0.25. As we move away from full-phase and towards quadrature (90$\degree$), all worlds have \agphi~values below 0.3 (a perfectly-reflecting Lambert sphere would have \agphi~equal to $\pi^{-1}\approx0.32$ at quadrature) and the relative differences between these two groups shrinks. We are particularly interested in the phase region near quadrature as this phase can be accessible to HWO even in the limiting case of a face-on orbit. Note that Figure~\ref{fig:phase-functions} in the Appendix shows these phase curve data normalized to unity at full phase (i.e., the phase function). Figure~\ref{fig:giants} in the Appendix displays the collection of \agphi~phase curves and the median \agphi~for gas giants only which may useful for directly imaging exoplanets with the Nancy Grace Roman Space Telescope Coronagraphic Instrument \citep[CGI;][see Section~\ref{sec:discussion}]{Bailey2023}. 

\begin{figure}
    \centering
    \includegraphics[width=0.8\linewidth]{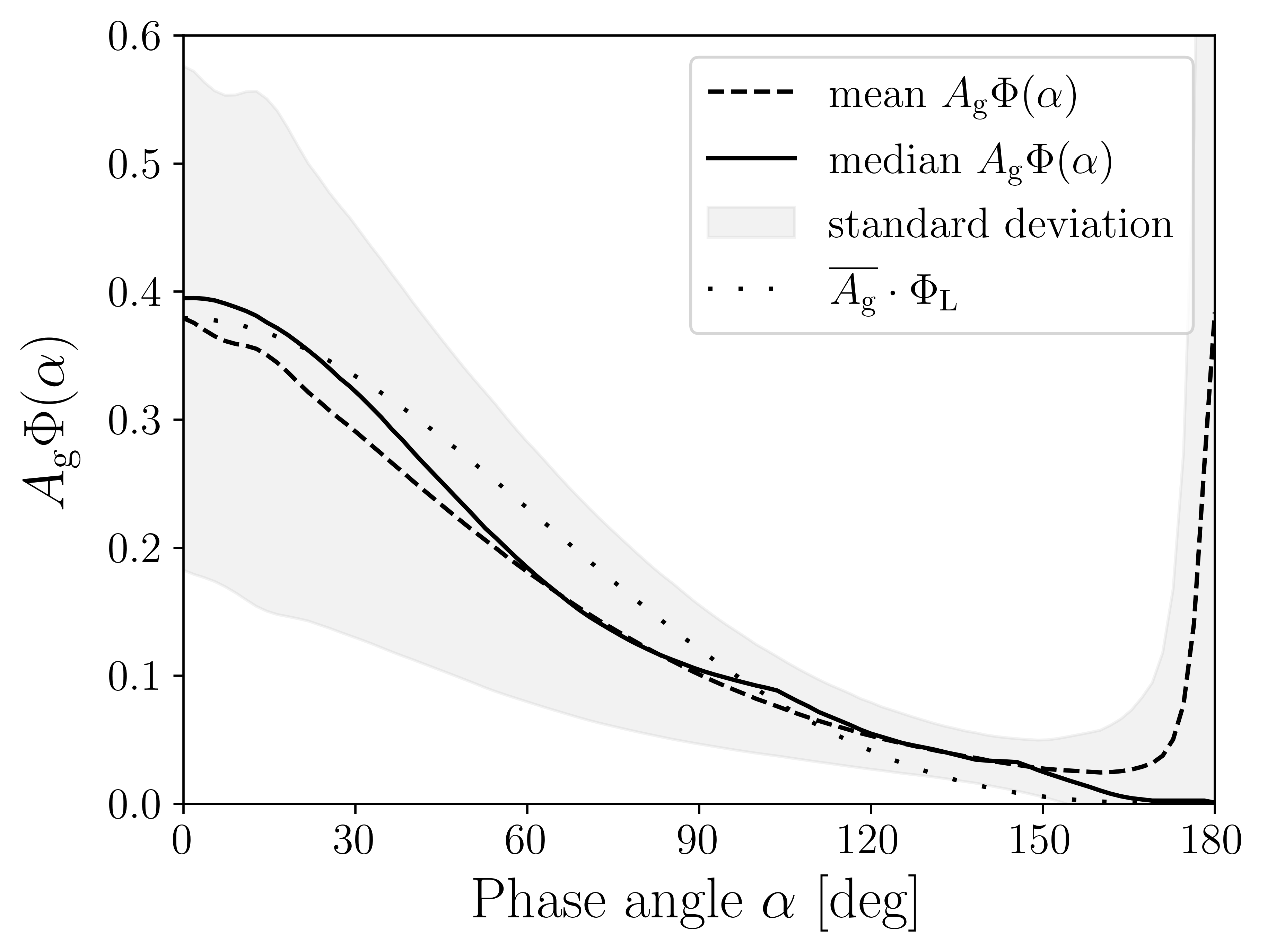}
    \caption{Comparison of the average \agphi~against the median \agphi~of our dataset. The standard deviation is highlighted in gray. Dotted line represents the average solar system geometric albedo multiplied by the Lambertian phase function.}
    \label{fig:median-vs-mean}
\end{figure}

Figure~\ref{fig:median-vs-mean} shows both the average and median phase curve for our dataset. While the average and median curves agree across the range of phases most applicable to HWO, their largest differences occur towards full phase and at extreme crescent phases. The difference at crescent phase is more extreme and is driven by the extreme forward scattering behaviors in Titan's phase curve. The less extreme difference near full phase is simply due to the strong increase in \agphi~for Jupiter and Venus at illuminations greater than quadrature. For the remainder of this work, we use the median solar system phase-dependent \agphi~values in our analyses to avoid outliers such as Titan having a disproportionate influence on our results. 

Figure~\ref{fig:median-vs-mean} also shows an alternative way to represent \agphi~using information from the solar system: multiplying the average geometric albedo of the solar system with the Lambertian phase function. We find that this approximation is within one standard deviation of the solar system \agphi~for phase angles between 0\degree~and 120\degree. Figure~\ref{fig:median-vs-mean} demonstrates that a mean geometric albedo, when combined with the Lambert phase function, sufficiently captures our the diversity of phase curves across the solar system. 

\begin{figure*}[ht]
    \centering
    \includegraphics[width=\linewidth]{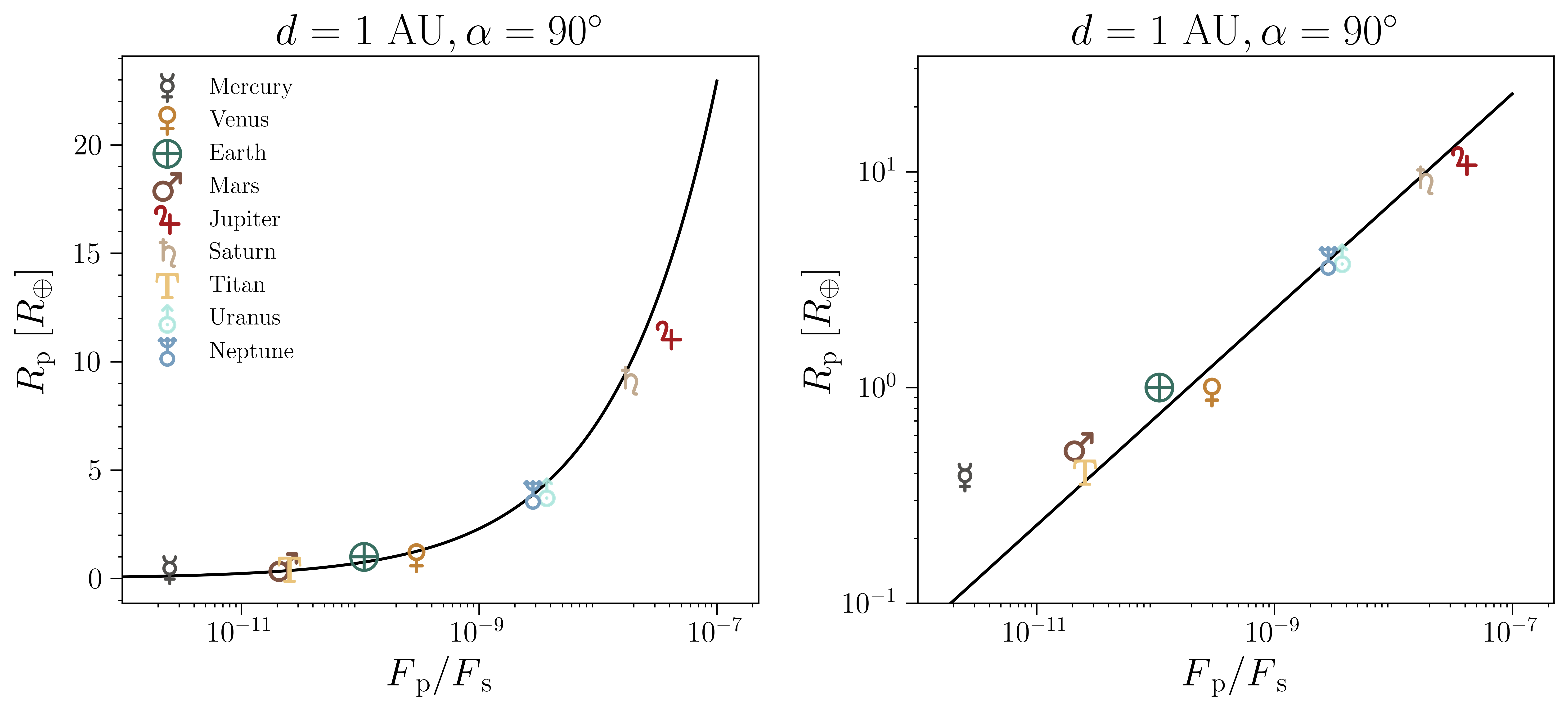}
    \caption{Left panel: Planetary radii calculated from using the median solar system reflectivity for a range of planet-to-star flux ratios (black line), assuming a planet-star separation of 1 AU and a phase angle of 90\degree. Symbols represent the radii and flux ratios of solar system bodies, calculated using their true reflectivity at 90\degree~and assuming they all have a planet-star separation of 1 AU. Right panel: Same as left panel but in log-log space.}
    \label{fig:avg_agphi}
\end{figure*}

\subsection{A Simple Test of the Median Solar System Phase Curve} \label{sec:sstest}

We first conduct a simple test to explore the effectiveness of inferring the radius of a directly imaged, solar system-analog planet in the V band if we assume an \agphi~value equivalent to the solar system median, \medagphi. We assume that we have constrained the planet's orbit \textit{a priori} such that we already know both the phase angle at the time of observation (assumed to be 90$\degree$) and the planet-star separation (assumed to be 1\,AU). Using Equation~\ref{eq:fluxratio} and assuming \agphi~= \medagphi, we can then calculate the estimated radius for a given planet-to-star flux ratio. To assess how accurate our estimated radii are compared to fiducial values, we use the true radius of each solar system body and its individual value of \agphi~at 90$\degree$ to calculate the corresponding flux ratio. An implicit assumption is, then, that we are not adjusting the solar system world's reflectivity despite changing its orbital distance to be 1\,AU.

\begin{figure*}[ht]
    \centering
    \includegraphics[width=0.8\linewidth]{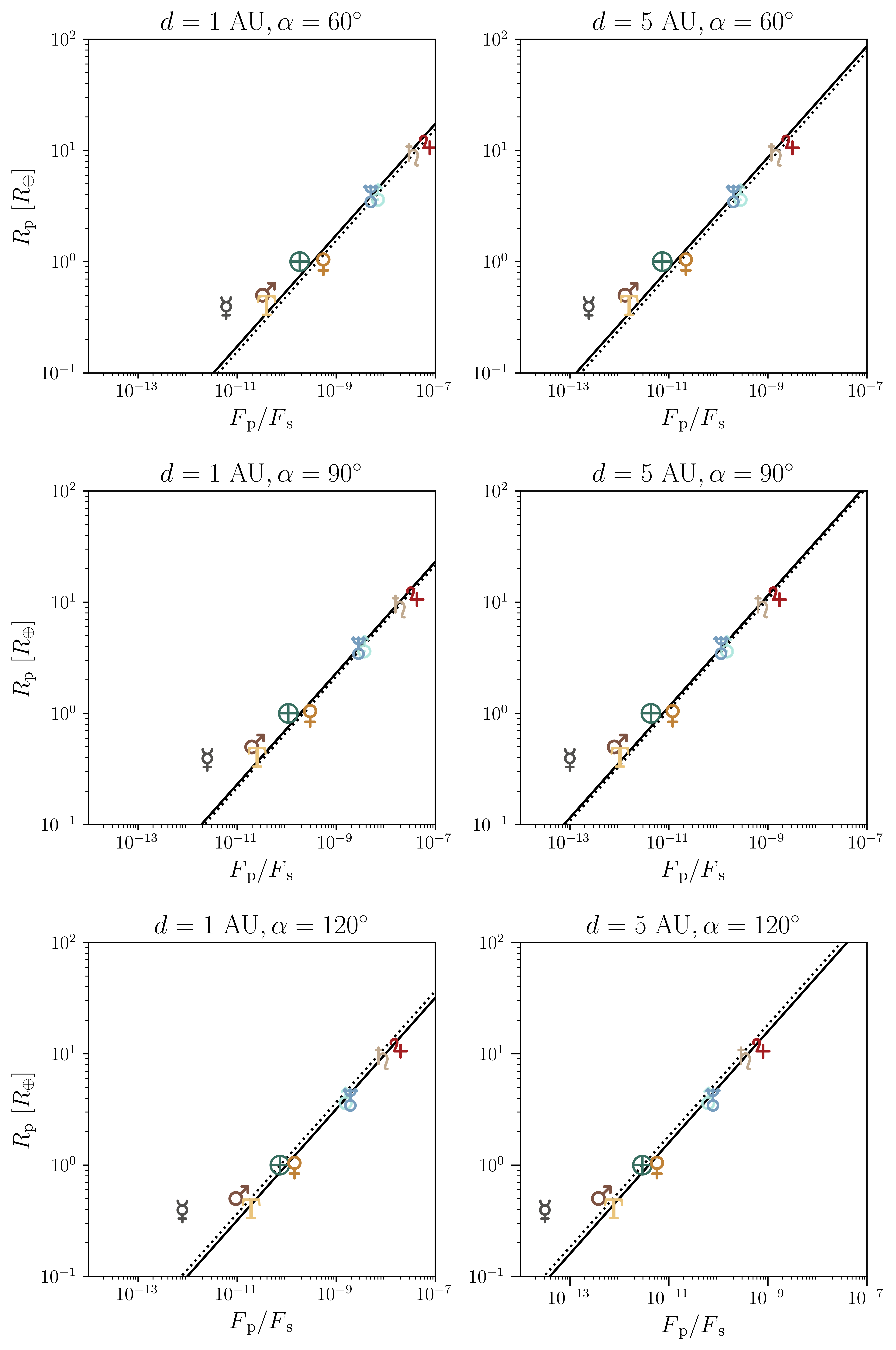}
    \caption{Solid line represents planetary radii calculated from using the median solar system reflectivity for a range of planet-to-star flux ratios, this time assuming varying planet-star separations of 1 AU and 5 AU, and observed phase angles ranging from 60\degree~to 120\degree. Symbols represent the radii and flux ratios of solar system bodies, calculated using their true reflectivity at each specified phase angle and planet-star separation. Dotted line represents planetary radii calculated using average solar system geometric albedo multiplied by the Lambertian phase curve.}. 
    \label{fig:avg_agphi_grid}
\end{figure*}

Figure~\ref{fig:avg_agphi} shows results from the experiment where we ``observe'' all of the solar system worlds at 1\,AU around a Sun-like host. The symbols plotted in Figure~\ref{fig:avg_agphi} represent the true radius of each planet. These results demonstrate that, in general, the fiducial radii agree well with the estimates provided by the solar system median \agphi. Such a result should not be surprising, though, as the adopted phase curve is derived from the same solar system worlds we are fitting to. We repeat this exercise across a grid of phase angles (60$\degree$, 90$\degree$, and 120$\degree$) and planet-star separations (1\,AU and 5\,AU) in Figure~\ref{fig:avg_agphi_grid}. We find that the average solar system geometric albedo (0.38) multiplied by the Lambertian phase function (represented by the dotted lines in Figure~\ref{fig:avg_agphi_grid}) is a sufficient first guess for representing the median solar system \agphi~and deriving comparable radii estimates.

\subsection{Accuracy and Precision}
\label{sec:precision}

\begin{figure*}
     \centering
     \includegraphics[width=0.8\linewidth]{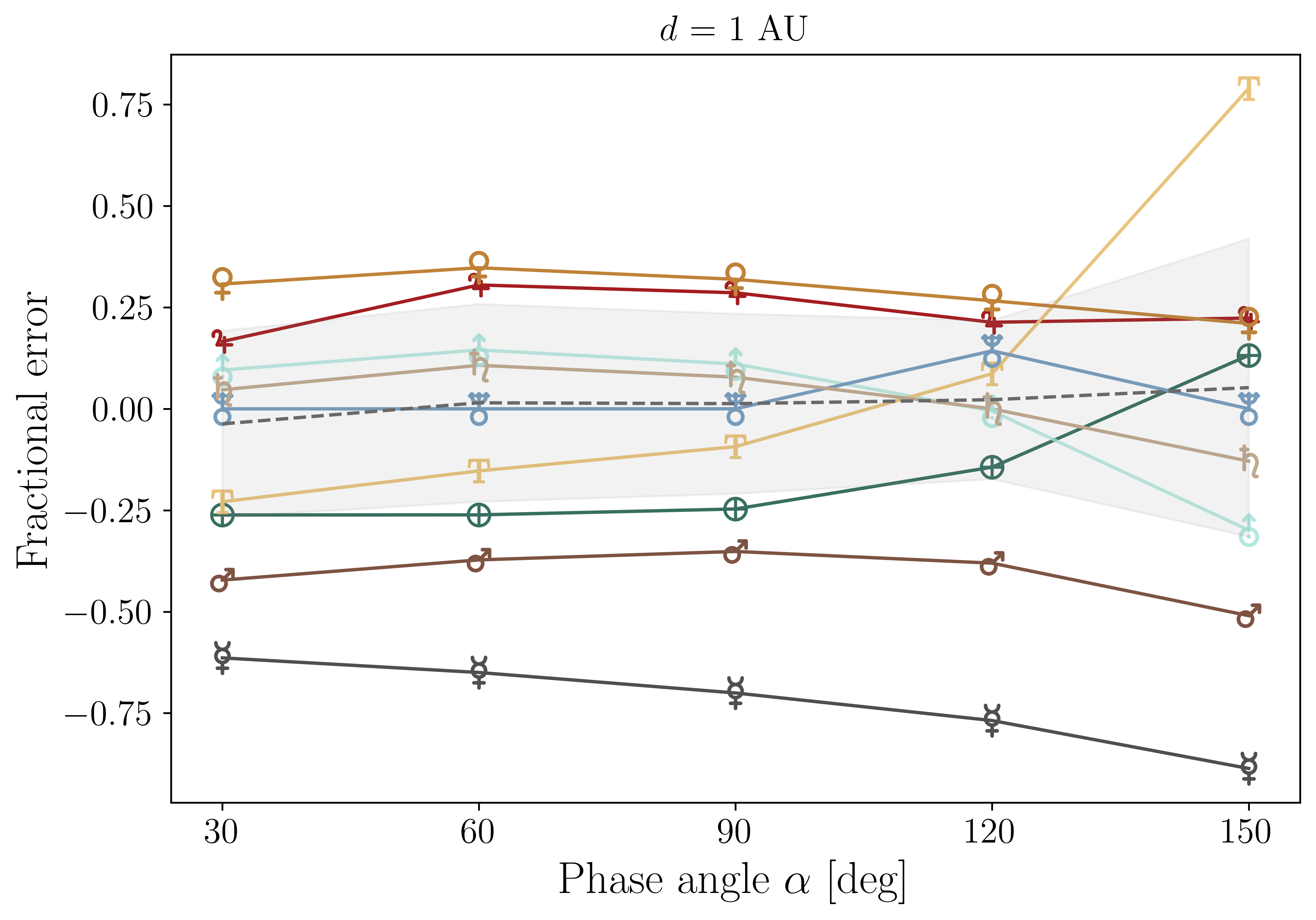}
     \caption{The fractional error of the radius predicted using the median solar system \agphi~compared to the true radius for each solar system body, across different phase angles, when assuming the planet-star separation is 1 AU. The dotted line represents the average fractional error of our dataset, and the gray region highlights the $\pm1\sigma$ range of fractional errors in our dataset. Given that the median phase function is independent of orbital distance, and given that we have not modified the atmospheres of the planets based on their orbital distance, the inferred solar system planetary radius fractional errors are independent of orbital distance.}
     \label{fig:precision}
\end{figure*}

To assess both the accuracy and precision of our approach of estimating planetary radii assuming \agphi~= \medagphi, we calculate the fractional error of the radius predicted by our method against the true value across different phase angles. Figure~\ref{fig:precision} displays the fractional error with respect to phase angle when assuming the planet-star separation is 1 AU. For a planet with a Jupiter-like reflectivity at 1 AU, we overestimate the radius by ~$16-30$\%, depending on the observed phase. At 60$\degree$, our error for a Jupiter-like planet peaks, and we estimate a radius of 14.6~R$_\oplus$ instead of 11.2~R$_\oplus$.

For a planet with a Uranus-like reflectivity observed at 30$\degree-120\degree$, using the solar system median \agphi~results in an overestimation of the radius up to 14\%, but as low as $\sim$0\% at 120$\degree$. At more extreme phase angles (e.g., 150$\degree$), the error drops to an underestimate of 31\%. For a planet with an Earth-like reflectivity, the fractional error for the estimated radius ranges from $-26\%$ to $+13\%$. In general, these results show that, for solar system worlds, adopting $\medagphi$ when interpreting planet-to-star flux ratios can result in a bias ranging from -50\% to $+35\%$.

The exception to this is Mercury. Using the solar system median underestimates the radius of a planet with a Mercury-like reflectivity by up to 75\%, depending on the observed phase. This error is so much larger than for the other planets because Mercury, unlike the rest of our sample, is an airless world, which is why in Section~\ref{sec:montecarlo} we discuss priors that exclude Mercury. 

Figure~\ref{fig:precision} also shows for which phase angles our methodology is most precise, i.e., which angle displays the lowest spread of fractional errors among the planets in our dataset. For extremely large phase angles, $>150\degree$, there is the largest spread of fractional errors. This primarily is due to Titan, which is uniquely reflective at large phases, although this phase range remains problematic even when omitting Titan. Therefore we do not recommend applying our \medagphi~approach to direct imaging observations at these large phase angles, both because our spread of fractional errors is high in this phase range, but also because our understanding of our solar system bodies' phase curves at higher phases remains uncertain and unconstrained (see faded lines in Figure~\ref{fig:solarsystem_agphi}). Excluding airless worlds like Mercury, our method is most precise (i.e., smallest spread in fractional error) at 120$\degree$, followed by 90$\degree$. When considering Mercury in our dataset, however, the (wider) spread is lowest at smaller phase angles (30$\degree$), because Mercury's reflectivity is considerably lower than those of the rest of the planets, especially as phase angle increases (see Figure~\ref{fig:solarsystem_agphi}). For this reason, we exclude Mercury from the rest of our analysis. 

\subsection{Testing a Solar System Phase Curve Prior}
\label{sec:montecarlo}

In previous sections we have discussed using the solar system median \agphi~to calculate the planetary radius. Here, we instead use the entire distribution of our solar system phase curve dataset as a ``prior'' for determining planetary sizes from reflected light direct imaging observations. This prior is determined by fitting a lognormal distribution to the solar system phase curves at any specified phase angle. Table~\ref{tab:logn_distribution} describes this lognormal distribution.

The experiment proceeds in a Monte Carlo fashion where each instance randomly draws an ``observed'' V-band planet-to-star flux ratio from a Gaussian alongside random draws from Gaussians for both the phase angle and orbital distance (representing uncertainty in an orbit that we previously fitted to astrometric measurements). Thus, we are mimicking the photometric and astrometric constraints that HWO could deliver for an exoplanetary target. The random draws are combined with random sampling of the \agphi~prior to generate a posterior for the planetary radius. The widths of the flux ratio, phase angle, and orbital distance Gaussians are adjustable to enable the exploration of different observing scenarios. Comparing the radius posterior to the known input radius then quantifies the effectiveness of the solar system \agphi~prior. All Monte Carlo experiments are run for 100,000 instances.

\begin{table}[h]
    \centering
    \begin{tabular}{|c|c|}
        \hline
         Phase angle & Prior \\
        \hline
         0$\degree$ & $\mathcal{LN}(\mu=-1.00, \sigma=0.494)$  \\
         30$\degree$ & $\mathcal{LN}(\mu=-1.26, \sigma=0.525)$  \\
         60$\degree$ & $\mathcal{LN}(\mu=-1.72, \sigma=0.511)$  \\
         90$\degree$ & $\mathcal{LN}(\mu=-2.28, \sigma=0.465)$  \\
         120$\degree$ & $\mathcal{LN}\mu=-2.90, \sigma=0.430)$ \\
         150$\degree$ & $\mathcal{LN}(\mu=-3.72, \sigma=0.735)$ \\
         \hline
    \end{tabular}
    \caption{The prior is a lognormal fitted to the natural log of the solar system $\agphi$ values (excluding Mercury) at each specified phase angle. Prior is available at higher phase-angle resolution on GitHub.}
    \label{tab:logn_distribution}
\end{table}

\begin{figure}[h]
    \centering
    \includegraphics[width=1\linewidth]{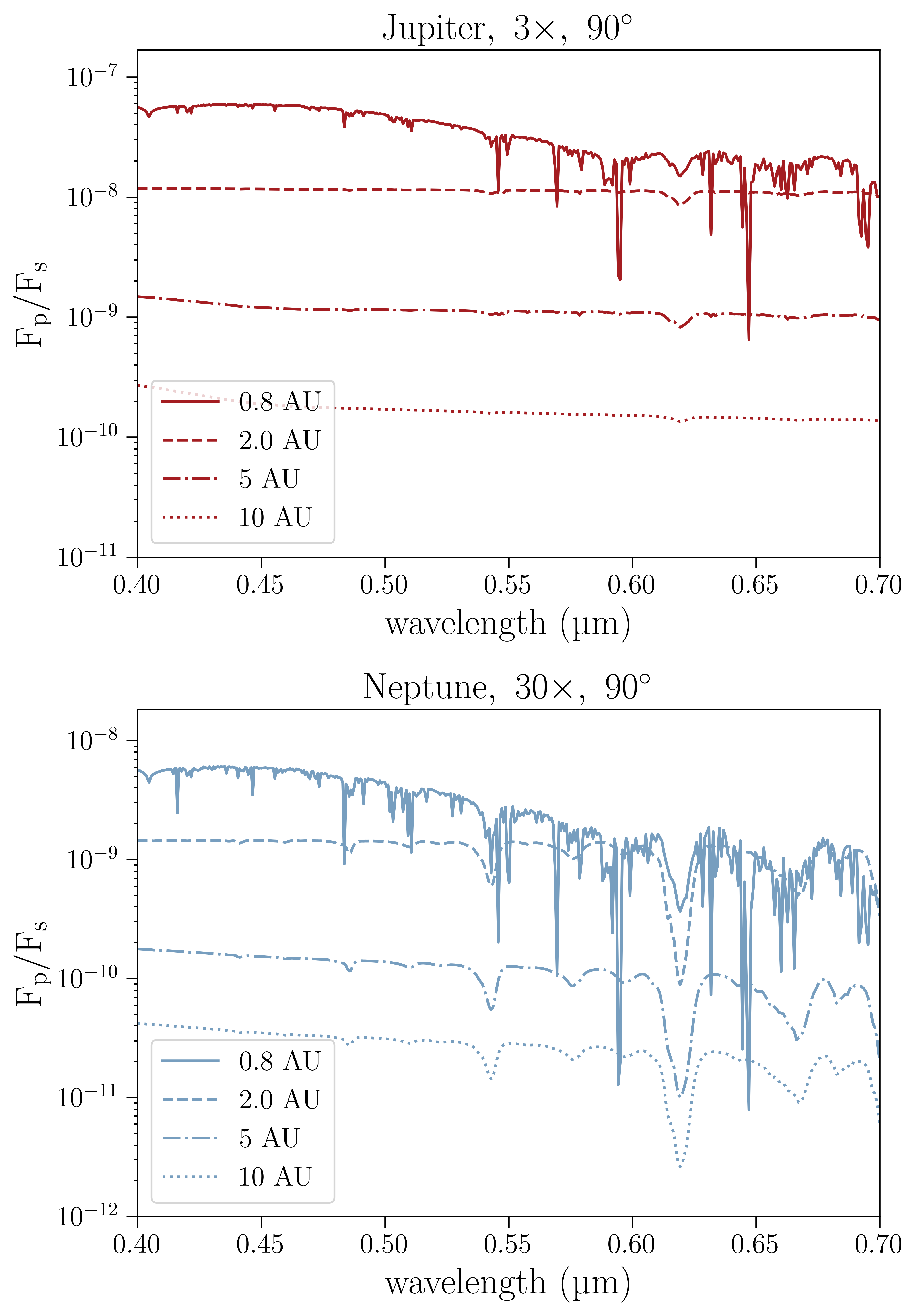}
    \caption{Reflected light spectra converted from \citet{Cahoy:2010} albedo spectra of Jupiters and Neptunes observed at 90\degree~at varying semi-major axes. The simulated Jupiters have metallicities of 3$\times$; the simulated Neptunes have metallicities of 30$\times$.}
    \label{fig:cahoyspectra}
\end{figure}

To test our method, we take the synthetic reflected light albedo spectra of Jupiter and Neptune analogs from \citet{Cahoy:2010}. These spectra\,---\,generated using a cloud-coupled radiative-convective model combined with an albedo spectra model\,---\,explore a range of planet-star separations, cloud species, metallicities, and observed phase angles. We select their Jupiter and Neptune exoplanet analogs observed at phase angles of 90$\degree$ with planet-star separations of 0.8, 2, 5, and 10 AU. We choose metallicities of 3$\times$ and 30$\times$ the solar abundance of heavy elements for the Jupiter and Neptune analogs, respectively. The Jupiter and Neptune models span cloud-free conditions at the highest insolations (0.8\,AU), water cloud-dominated at intermediate insolations (2\,AU),  and ammonia and water cloud-dominated at the lowest insolations (5\,AU and 10\,AU). We convert the \citet{Cahoy:2010} \agphi~spectra of the selected models (spanning wavelengths of 0.35--1\,$\upmu$m) to units of planet-to-star flux ratios using Equation~\ref{eq:fluxratio}.  The resulting spectra are shown in Figure~\ref{fig:cahoyspectra}.

\begin{figure*}[h]
    \centering
    \includegraphics[width=0.8\linewidth]{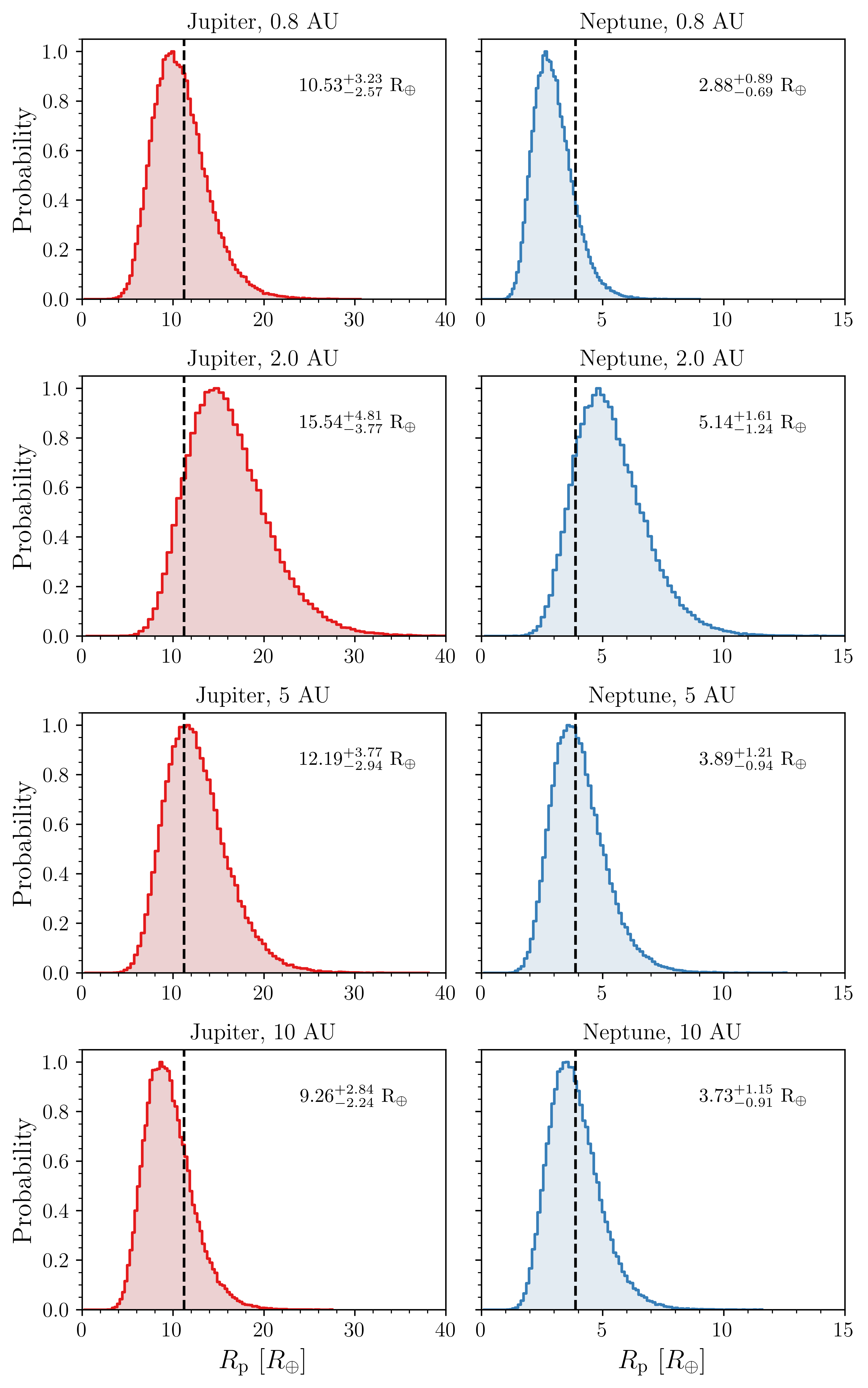}
    \caption{Distributions of inferred radii resulting from our Monte Carlo experiments, which sample from a lognormal \agphi~distribution and assume 10\% errors on the photometric flux, phase angle, and planet-star separation. All cases assume a phase angle of 90 degrees. Annotated radii values are the median and 16\%-84\% confidence intervals of our posteriors. Dotted lines represent the true radii of Jupiter or Neptune.}
    \label{fig:montecarlo}
\end{figure*}


The results of the Monte Carlo process are shown in Figure~\ref{fig:montecarlo}, using the solar system \agphi~dataset excluding Mercury. We assume 10\% errors for the photometric flux, phase angle, and planet-star separation. For a Jupiter at 0.8 AU observed at 90\degree~our Monte Carlo model retrieves a radius of $10.53^{+3.23}_{-2.57}~\textrm{R}_\oplus$. The posterior for this case is centered near the true value and has a 68\% confidence interval of +31\%/-24\% around the median. We find that for Jupiters at 0.8 AU and 5 AU, and for Neptunes at 5 AU and 10 AU, our posteriors remain accurate and precise\,---\,the median of our posteriors are $<10\%$ away from the true value, and our 68\% confidence intervals remain +31\%/-24\% around the median.

However, there are several cases where we either underestimate or overestimate the radius. For the less reflective Jupiters at 10 AU with water and ammonia clouds, we underestimate the radius by 17\%; however we still infer the true radius within 1-$\sigma$. For the more reflective Jupiters and Neptunes at 2 AU with water clouds but no ammonia clouds, our model infers an overestimated radius 38\% and 32\%, respectively, off from the true value. Despite these offsets, we still infer the true radius for all of these cases within 1.2-$\sigma$. For the dark cloud-free Neptunes at 0.8 AU, we underestimate the radius by 25\% and are again within 1.2-$\sigma$ of the fiducial value.

\begin{figure*}[ht]
    \centering
    \includegraphics[width=0.8\linewidth]{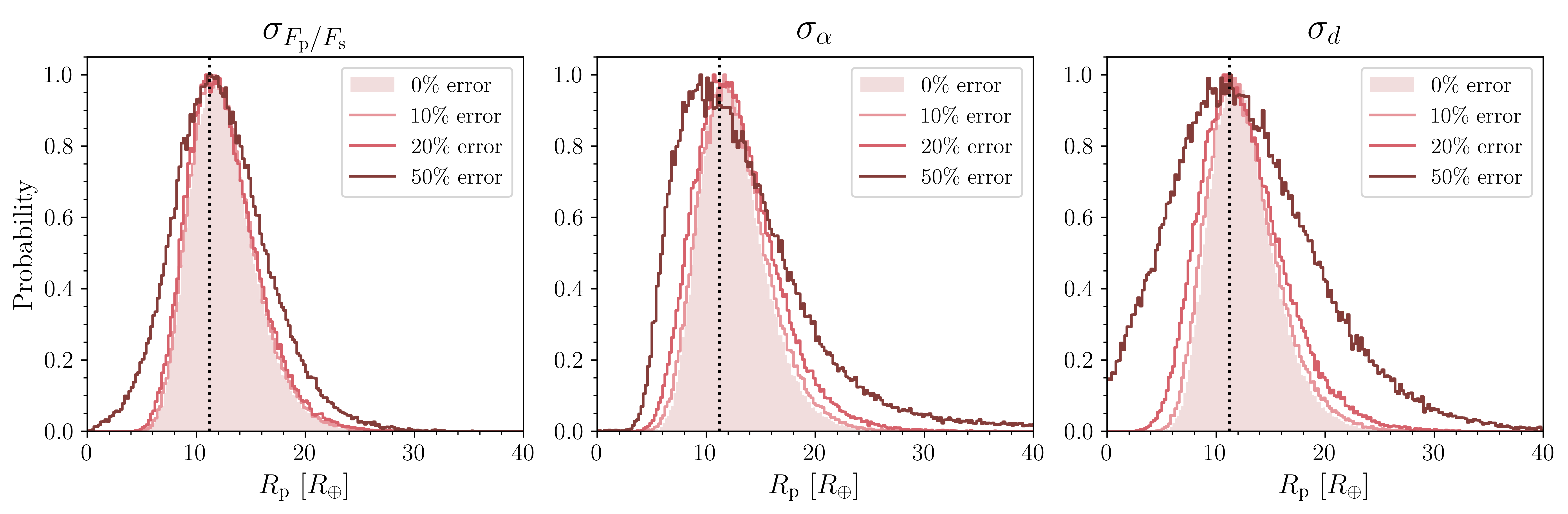}
    \caption{Sensitivity tests for the Jupiter 5 AU case. Left panel: Radius posteriors assuming the error on photometric flux varies from $0\% - 50\%$, while phase angle and planet-star separation are perfectly known. Center panel: Radius posteriors assuming the error on phase angle varies from $0\% - 50\%$, while photometric flux and planet-star separation are perfectly known. Right panel: Radius posteriors assuming the error on planet-star separation varies from $0\% - 50\%$, while photometric flux and phase angle are perfectly known. Dotted lines represents true radius value of Jupiter.}
    \label{fig:montecarlo-errors}
\end{figure*}

We rerun the Monte Carlo model, this time varying the amount of uncertainty on the observed phase angle, planet-star separation, and photometric flux to see if our results are particularly sensitive to any one parameter. We choose the Jupiter 5 AU case and iterate through a range of uncertainties of 10\%, 20\%, and 50\% for the phase angle $\alpha$, while fixing the uncertainties for the planet-star separation $d$ and the planet-to-star flux ratio to zero. We do this again for the planet-star separation and phase angle separately, as seen in Figure~\ref{fig:montecarlo-errors}. We find that at 10\% or 20\% errors in either the planet-star distance, the phase angle, or the photometric flux, the dominant source of uncertainty in the radius is due to the \agphi~prior. Only when we reach 50\% errors in the orbital parameters or the photometric flux do we see a notable impact on accurate radius retrieval. Therefore, we find that 10\%--20\% errors in photometry and on orbital parameters are sufficient for the purposes of constraining planetary radii. 

\section{Discussion}
\label{sec:discussion}

Planetary size is a fundamental parameter that is often difficult to constrain from reflected light observations due to the so-called ``radius-albedo'' degeneracy. The prior developed above\,---\,based on observed solar system phase curves\,---\,accurately reproduces the radii of modeled Jupiter- and Neptune-like worlds to within 40\%. The subsections below discuss the assumptions that went into our curated dataset as well as the ways in which our technique can help or complement other approaches to inferring exoplanetary sizes from direct imaging observations.

\subsection{Comparison to Similar Studies}

Retrieval studies have shown that the planetary radius is not only degenerate with surface albedo, but also with surface pressure, cloud thickness, atmospheric abundances, and surface compositions \citep{nayaketal2017, fengetal2018, carrion-gonzalez:2020, Gilbert-Janizek:2024, salvadoretal2024, Zelakiewicz:2026}. Disentangling radius from reflectivity is often an early step towards characterizing a directly imaged planet.

\citet{nayaketal2017} explored the radius-albedo degeneracy in reflected light by assessing how unconstrained reflectivity can impact the retrieval of the planetary radius. For modeled giant extrasolar planets, with no prior constraint on the radius, they retrieved planetary radii within a factor of 2 of the true value (i.e., up to 100\% error). \citet{carrion-gonzalez:2020} were also able to constrain planetary radii within a factor of 2 for cold gas exoplanets with thick and thin cloud coverage.

We improve on these earlier modeling constraints with our solar system prior. We find that for giant planets we are able to retrieve the radius within $\sim$40\% of the true value, with some cases within 10\%. Of course, in the case of our Jupiters, there is a physical upper limit to how large planets can be. Additional physics- and modeling-based constraints could be applied to limit the upper bounds on the size of an evolved and cool Jovian world \citep[e.g.,][see Figure 14]{Morley:2024}. This upper size constraint is not folded into our Monte Carlo simulation, but it will further narrow the range of plausible radii values. 

These improvements in radii constraints could in turn benefit constraints on the planet's atmospheric properties. Indeed, \citet{carrion-gonzalez:2020} found that an unknown planet radius can prevent the detection of the presence of clouds as well as interfere with accurate constraints on methane abundances. They found that even modest improvements to the uncertainties on the planetary radius (ranging from 1\% to 50\%, comparable to the uncertainties found in our work) steadily led to better estimates of cloud optical thickness and methane abundance, especially in their thick-cloud scenarios.  

Several studies have also investigated the optimal phase angle to observe a planet that best constrains the planetary size. \citet{nayaketal2017} tested phases ranging from 30$\degree$ to 120$\degree$ and found that uncertainty in radius improves for phase angles past quadrature. When comparing single phase observations of 37$\degree$, 85$\degree$, and 123$\degree$, \citet{Carrion-Gonzalez:2021} also found that uncertainty in radius was most improved at $\alpha = 123\degree$, with a maximum error of 35\% from the true value. We similarly find in Figure~\ref{fig:precision} that using the median \agphi~is most precise at phase angles of 120\degree; however, our errors are largest at extreme phase angles of 150\degree~and beyond.

\subsection{Limitations and Assumptions}

In total, we include nine solar system planets and moons in our analysis. We make our collection of phase curves publicly available, allowing others to build their own custom priors as they see fit. We also provide example code on GitHub that replicates our Monte Carlo routine and generates radius posteriors. We acknowledge the small sample size inherent in leveraging solar system bodies. It is entirely possible that the distribution of geometric albedos and phase functions in the Solar System is not representative of the exoplanets HWO will find via direct imaging. Our solar system \agphi~distribution may very well be biased against the true \agphi~distribution of exoplanets discovered with HWO, and of exoplanet populations in general. Previous work has revealed that systems are often not like our own; for example, super-Earths and mini-Neptunes are the most common exoplanets found to date, yet they are not represented in our Solar System \citep{Mulders:2015, Kopparapu:2018, Mulders:2019, Winn&Fabrycky:2015}. Hot Jupiters are another example of a planet archetype not present in our Solar System. Secondary eclipse measurements have found that hot Jupiters orbiting Sun-like stars can be dark, with a commonly quoted average visible geometric albedo of 0.1 \citep{Schwartz&Cowan:2015, Heng&Demory:2013}. This is an example of a type of planet unrepresented by our dataset with a geometric albedo lower than Mercury (see Figure~\ref{fig:solarsystem_agphi}), although HWO will not observe hot Jupiters.  We argue that this distribution is still useful as a prior in the early stages of retrievals of HWO observations, as the alternative is an uninformed uniform prior. 

In addition to an intrinsically small sample size, we make our sample smaller by making careful cuts to the planets and moons represented in this analysis. In this work we find that a prior for \agphi~based on the solar system is most precise when we exclude the outlier Mercury. Mercury is extremely dim due to its rocky, space-weathered surface. Including Mercury in our distribution would bias our \medagphi~low when attempting to apply it to worlds with atmospheres. Likewise, using the distribution of \agphi~for the solar system on a planet with a Mercury-like reflectivity would underestimate its radius. We therefore expect that this approach would be sub-optimal when used on airless worlds. We could triage this scenario by using the reflected light spectrum of the planet itself to help us identify it as an airless world or, potentially, by applying atmospheric escape arguments from the Cosmic Shoreline \citep{Zahnle&Catling:2017}. If the planet's spectrum is similar to that of Mercury or the Moon \citep{Holsclaw:2010}, we would recommend inferring its radius using a different approach than ours. 

In our analysis we have excluded icy moons, although we do include a phase curve of Europa in our publicly available dataset. This is a polynomial phase curve fit to Cassini/ISS CL1GRN data from the Millennium flyby of Jupiter \citep{Mayorga:2020}. The phase coverage of the dataset is mostly limited to extreme phase angles ($ 1\degree <  \alpha < 20\degree$) with a few observations ranging from $77\degree$ to $140\degree$. We omit Europa, which has a strong peak at lower phase angles due to backscattering from the icy and snowy surface, because of its lack of an atmosphere. As in the case of Mercury, HWO would need to use spectroscopy to identify airless, ice-covered worlds \citep[e.g.,][]{Cartwright:2025}.


We also neglect Saturn's rings, both for simplicity and because they may not be long-lived \citep{Kempf:2023, Durisen:2023}. However, they can have a sizable impact on planetary reflectivity. \citet{Dyudina:2005} find that the apparent luminosity of a modeled ringless Saturn increases with the inclusion of Saturn-sized rings by a factor of 2 or 3. This can translate to anywhere from a modest increase to over a doubling in geometric albedo, depending on the obliquity of the rings as well as the geometry of the planet with respect to the observer \citep[their Figure 9]{Dyudina:2005}. Therefore, it could be challenging to differentiate a large bright planet from a smaller one with rings. However, the asymmetries in the full phase curve (comparing 0\degree~to 180\degree with 0\degree~to -180\degree) is an indicator of the presence of rings, allowing us to distinguish the two scenarios. 

We also assume that the planet's light in the V-band flux is dominated by reflected light from the star. This may not be the case for young planets which are distant from their host stars, and thus produce emission which is dominated by the escape of internal heat. Beta Pic b is an extreme example of a planet that is dominated by thermal emission over reflected light in the optical, due to its young age. \citet{Males2014} imaged Beta Pic b in the optical, albeit at redder wavelengths than we consider, and found a contrast of $1.63\times 10^{-5}$ for a planet-star separation of 10 AU \citep{Lacour2021}. Naively applying Equation~\ref{eq:fluxratio} and assuming a medium solar system $\agphi$ of 0.1 at a phase angle of $90^\circ$ yields an estimated planetary radius of $\sim$270 $R_J$. This absurdly high estimate is due to the planet's hot temperature ($\sim$1700~K) and young age ($~\sim$20 Myr) \citep{Males2014}. This will become a trickier distinction when a young planet is imaged at separations closer to the host star where the thermal and reflected contributions may be comparable in the optical.

Finally, in this work we have assumed that the phase angle and planet-star distance are known from prior astrometric observations of the system. The 10\% uncertainties on orbital distance and phase angle that we adopt in our baseline study are consistent with earlier HWO-focused spectral retrieval works that have shown that prior knowledge of the planet's semi major axis and phase angle are needed to accurately infer planetary bulk properties and the atmospheric state \citep{salvadoretal2024, damianoetal2025,zelakiewicz_inprep}. To obtain these orbital solutions, HWO will need several epochs of astrometric and photometric observations prior to any characterization work \citep{Guimond&Cowan:2019}. Determining the orbital information for planets is nontrivial: a planet may be undetected at a given epoch because it is either inside the telescope's inner working angle, or because it is imaged at an orbital phase where the planet is not bright enough for the instrument's contrast noise floor \citep{Greco&Burrows:2015, Guimond&Cowan:2019}. Furthermore, a detected planet may likely exist within a multi-planet system, giving rise to a ``confusion problem'' where it is unclear which detection belongs to which planet \citep{Hasler:2026}.

\subsection{Applications of Our Approach and Complementary Approaches}

Our statistical solar system phase curve prior both complements and augments existing approaches to inferring a planetary size from reflected-light direct imaging measurements. For Earth-like planets that display a detectable Rayleigh scattering slope, the \textit{a priori} known phase curve for an optically thick Rayleigh scattering medium enables the inference of a planetary radius from an observed spectrum, provided the orbit is constrained \citep{Madhusudhan:2012, fengetal2018, Gaudi:2020, salvadoretal2024}. Our prior could be adopted within these existing spectral retrieval models or, potentially more importantly, would have utility for cases where a Rayleigh scattering slope is not detectable. More specifically, our radius inference approach is applicable to both true Earth analogs as well as other planets of interest like hazy Archean worlds \citep{Arney:2016} and gas giants with high-altitude water and/or ammonia cloud decks \citep{Cahoy:2010}.

Another case where the solar system prior may be applicable is short-period planets orbiting white dwarfs, e.g.\ \citet{Vanderburg2020}. Old white dwarfs are less luminous ($\approx10^{-4}~L_\odot$) and small ($R_\mathrm{WD} \approx 0.014~R_\odot$), and thus a giant planetary companion could have a more favorable contrast for detecting reflected light, relative to a main-sequence host star. The most common white dwarfs are similar in effective temperature to our Sun ($T_\mathrm{eff} \approx 5000$ K), and thus V-band wavelengths may be similarly optimal for characterizing their planets. At orbital periods of $\approx 12$ hr orbiting a typical white dwarf ($M_\mathrm{WD} \approx 0.6~M_\odot$), the planet should receive a similar flux as the Earth receives from the Sun \citep{Agol2011}, and thus the solar system $\agphi$ prior may be relevant and may help determine the planet's size from the optical phase curve, although thermal emission would also make this feasible \citep{Limbach2022}.  A caveat is that these planets may have had a very different history than the solar system planets, having survived the post-main-sequence phase of the white dwarf progenitor, and thus their atmosphere (or lack thereof) may be dissimilar to our solar system bodies.

In the near term, prior to the launch of HWO, our 
methodology may be applicable to exoplanets which are directly imaged with the the Nancy Grace Roman Space Telescope Coronagraphic Instrument \citep[CGI;][]{Bailey2023}.  A key feature of CGI is its ability to perform high contrast imaging at red-optical wavelengths, thus paving the way for the development of HWO.  Reaching contrasts of $<10^{-8}$ \citep{Krist2023}, Roman/CGI should be able to detect planets which are dominated by reflected light in the red-optical rather than thermal emission \citep{Lacy2019}. Although the number of directly-imaged exoplanets which will be studied with Roman/CGI is unknown, quickly estimating their radii will be valuable for triaging which planets to continue monitoring for further orbital and phase-curve characterization, as well as adding a radius prior in atmospheric retrievals.

Using a Solar System-based prior for \agphi~is one approach among complementary approaches for constraining planetary radii in reflected light. \citet{Carrion-Gonzalez:2021} proposed using multi-phase angle measurements to help break the radius-albedo degeneracy, as well as the other degeneracies that stem from an unconstrained radius. They found that simultaneously retrieving on both a small phase angle observation and a large phase angle observation (i.e. $\alpha=37\degree$ and $\alpha = 123\degree$) led to the most accurate estimates of the planet radius, with up to 50\% deviation from the true value. This radius uncertainty is comparable to what we find in our Monte Carlo simulations, and, more importantly, an observational program that includes multi-phase measurements on a target, as explored by \citet{Carrion-Gonzalez:2021}, would yield both the orbital fit and photometric brightness measurements that are required for our approach to inferring planetary size. Adding polarimetry to these multi-phase measurements could further improve radius estimates \citep{Sanghavi:2026}. 

Multiple repeat observations of the same system could have other benefits for radius constraints. \citet{Batra:2026} demonstrate that a planet's obliquity could cause seasonal variations in albedo because the time-varying change in the area of the planet that is being illuminated. These variations can be especially relevant in the cases of high-obliquity planets with Earth-like atmospheres that have markedly different climate states from our Earth, such as an Earth with an equatorial ice belt. An albedo that changes temporally could be leveraged to further help break a radius-albedo degeneracy, as the radius does not change with time. Multiple observations are needed regardless to constrain the planet's orbit, so this may be a promising avenue for planets with strong seasonal climate variations.

Combining photometric observations of planets in both the visible and thermal infrared wavelengths would provide additional information for inferring a planet's size. In the solar system, a widely-used approach to radius constraints for small bodies has been to combine observations in both the visible and the thermal infrared \citep{Harris&Lagerros:2002, Li:2011}. The infrared observations are sensitive to both the size and temperature while the visible observations constrain both the size and energy balance (via the surface albedo). In principle, a highly reflective body would be cooler and thus emit less in the thermal infrared. Together, observations from both wavelengths can constrain the total absorbed flux by the object and theoretically yield both the radius and the albedo. Likewise, combining visible light observations from HWO with mid-infrared observations from the Large Interferometer for Exoplanets (LIFE) mission will allow for more precise planetary radii measurements and maximize our scientific yield for atmospheric characterization in general \citep{Dannert:2022, Alei:2024}. As these worlds would have both well-measured sizes and reflected-light phase curves, any planets jointly observed by HWO and LIFE would represent some of the few opportunities to expand the dataset collected in this work for wide-separation planets.

Even with a constrained radius and albedo in hand, much more work needs to be done to characterize the planet as a whole. A planet may have an Earth-like reflectivity but not necessarily be Earth-like, and vice-versa. For example, \citet{Batra:2026} demonstrate that a planet with an Earth-like atmosphere could have very different climate states (e.g., ice-free, globally glaciated, or somewhere in between) and thus very different albedos. To meaningfully characterize a planet, a variety of bulk planetary parameters as well as constraints on the atmospheric and climate states are needed. 

If we are able to characterize enough exoplanets to have a statistical sample, as recommended by the Decadal Survey \citep[Astro2020; ][]{decadal2020}, we may then be able to detect correlations that enable tests of core theories in planetary evolution. For example, if we are able to constrain radii and, thus, albedos for a large population of Earth-sized planets in the habitable zone (25-30), we may be able to recover albedo trends that will allow us to test the habitable zone \citep{Tuchow:2025}. Our approach to inferring exoplanetary sizes via the application of a solar system-based prior is but one piece of the more-holistic approach to understanding exoplanets.

\section{Conclusions}
\label{sec:conclusions}
We emphasize the most important conclusions below:

\begin{itemize}
    \item We have amassed a dataset of visible-light phase curves of key solar system bodies from the existing literature, which we make publicly available on GitHub\footnote[1]{https://github.com/gsuissa/radius-albedo-degeneracy}\label{fn:shared}. 
    \item We created a publicly available prior based on solar system reflectivity that can be used for radius inference from reflected light direct imaging observations by fitting a phase angle-dependent log-normal to the dataset. 
    \item When we test our solar system \agphi~prior in a Monte Carlo approach on simulated Jupiter- and Neptune-like exoplanets from \citet{Cahoy:2010}, our inferred radii are always accurate within $1.2\sigma$.
    \item Achieving 10\%-20\% errors on the photometric flux, phase angle, and planet-star separation are sufficient for inferring planetary radii, as the source of error is dominated by the \agphi~prior. 
    \item Using the Lambert phase function multiplied by the average solar system geometric albedo (0.38) is a sufficient first guess for representing the median solar system \agphi~for phase angles between 0\degree~and 120\degree.
\end{itemize}

\begin{acknowledgments}
GS acknowledges that this material is based upon work supported by the National Science Foundation Graduate Research Fellowship under grant DGE-2140004, as well as the University of Washington Astrobiology Program. TDR appreciates funding support from NASA's Exoplanets Research Program (No. 80NSSC25K7149). Both TDR and EA acknowledge support from NASA's Nexus for Exoplanet System Science Virtual Planetary Laboratory (No.~80NSSC23K1398).
\end{acknowledgments}

\software{NumPy \citep{numpy}, Astropy \citep{astropy:2013, astropy:2018, astropy:2022}, Matplotlib \citep{matplotlib}, pandas \citep{pandas}, synphot \citep{synphot}.}

\appendix

\begin{figure}[ht]
    \centering
    \includegraphics[width=0.8\linewidth]{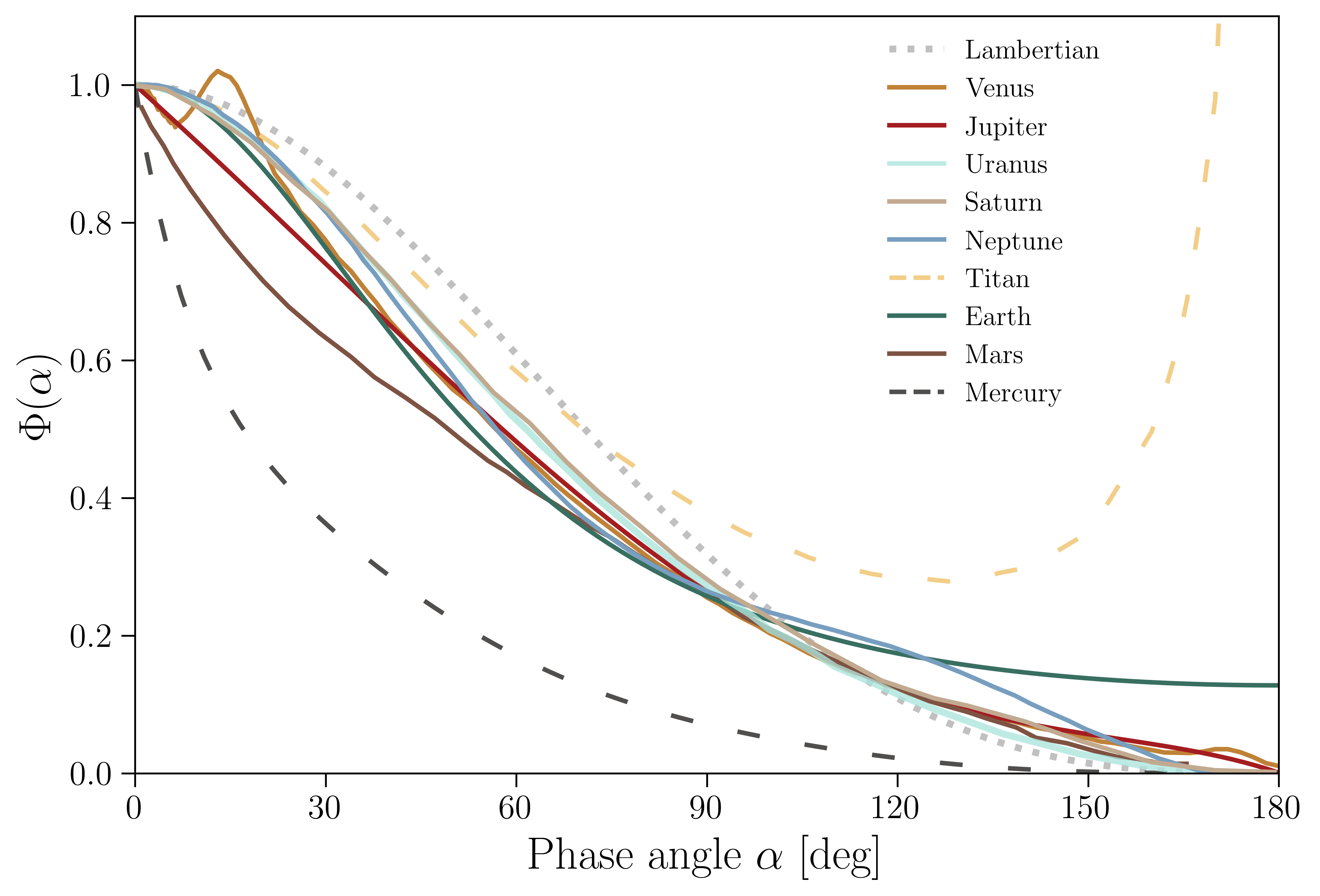}
    \caption{Normalized planetary phase curves (i.e., phase functions) for the solar system bodies in this work. The Lambertian phase function is shown as the gray dotted line.}
    \label{fig:phase-functions}
\end{figure}

\begin{figure*}[ht]
    \centering
    \includegraphics[width=0.8\linewidth]{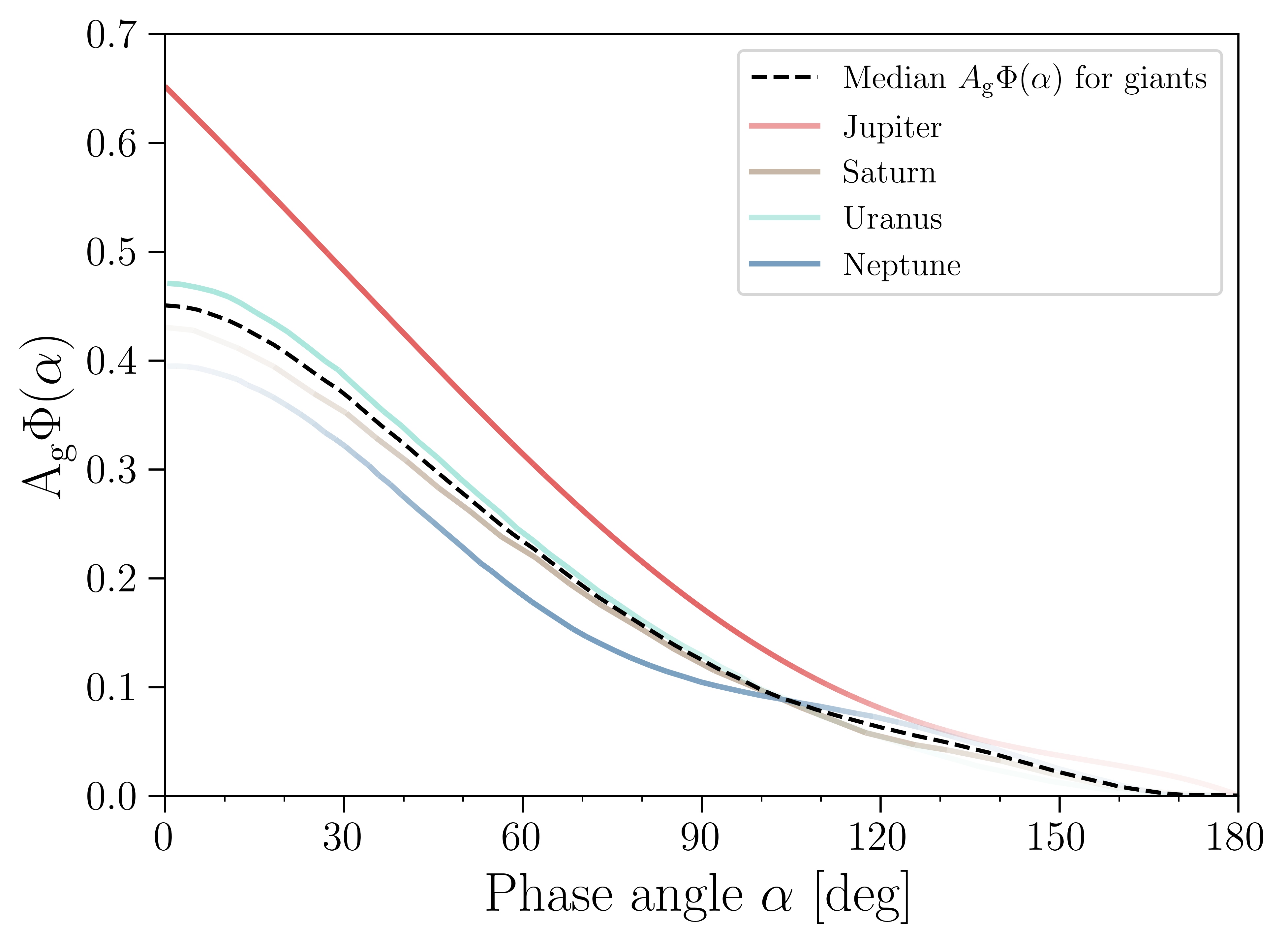}
    \caption{Collection of \agphi~phase curves close to V-band for giant planets only. Faded regions represent regions of phase angles where data is extrapolated.}
    \label{fig:giants}
\end{figure*}

\clearpage

\bibliography{bib}{}
\bibliographystyle{aasjournalv7}

\end{document}